\documentclass[journal]{IEEEtran}

\usepackage{iftex}
\usepackage{cite}
\usepackage{amsmath}
\ifPDFTeX
  \usepackage[T1]{fontenc}
  \usepackage{newtxtext,newtxmath}
\else
  \usepackage{fontspec}
  \usepackage{unicode-math}
\fi
\usepackage{graphicx}
\usepackage{booktabs}
\usepackage{siunitx}
\usepackage[hidelinks]{hyperref}
\usepackage{orcidlink}
\usepackage[capitalise]{cleveref}
\crefname{figure}{Fig.}{Figs.}
\Crefname{figure}{Fig.}{Figs.}
\crefformat{equation}{Eq.~(#2#1#3)}
\Crefformat{equation}{Eq.~(#2#1#3)}
\crefrangeformat{equation}{Eqns.~(#3#1#4)--(#5#2#6)}
\Crefrangeformat{equation}{Eqns.~(#3#1#4)--(#5#2#6)}
\crefmultiformat{equation}{Eqns.~(#2#1#3)}{ and~(#2#1#3)}{, (#2#1#3)}{ and~(#2#1#3)}
\Crefmultiformat{equation}{Eqns.~(#2#1#3)}{ and~(#2#1#3)}{, (#2#1#3)}{ and~(#2#1#3)}
\usepackage{balance}

\makeatletter
\@ifpackagelater{siunitx}{2021/05/17}
  {\sisetup{mode = text, reset-text-series = false, text-series-to-math = true}}
  {\sisetup{detect-all}}
\makeatother
\DeclareSIUnit\pu{p.u.}
\newcommand{\fz}{f_0}
\graphicspath{{figures/}}
\begin{document}
\bstctlcite{IEEEexample:BSTcontrol}

\title{Impact of Measurement-Calibrated Periodic Large Language Model Training Loads on System Frequency and Inter-Area Oscillations}

\author{Muhammad Haseeb Arshad\,\orcidlink{0000-0002-2036-1642}, Mohammed A. Abido\,\orcidlink{0000-0001-5292-6938}, and Qing Zhao\,\orcidlink{0000-0001-8205-9708}%
\thanks{This work was supported by the Interdisciplinary Research Center for Sustainable Energy Systems (IRC-SES) at KFUPM, Saudi Arabia. This work was also supported by the Natural Sciences and Engineering Research Council (NSERC), Canada. \emph{(Corresponding author: Muhammad Haseeb Arshad.)}}%
\thanks{M. H. Arshad and Q. Zhao are with the Department of Electrical and Computer Engineering, University of Alberta, Edmonton, AB T6G 2R3, Canada (e-mail: marshad4@ualberta.ca; qingz@ualberta.ca).}%
\thanks{M. A. Abido is with the Department of Electrical Engineering and the Interdisciplinary Research Center for Sustainable Energy Systems (IRC-SES), King Fahd University of Petroleum \& Minerals, Dhahran 31261, Saudi Arabia (e-mail: mabido@kfupm.edu.sa).}}

\maketitle

\begin{abstract}
Campuses that train large language models draw power that rises and falls with every training step, whereas grid studies assume synthetic waveforms that step about once per second. We derive the load from measured multi-node training jobs. The measured load is a nearly periodic step waveform at \SIrange{0.09}{0.10}{\hertz}, a tenth of the assumed frequency, with a fundamental amplitude of 5.5--15\,\% of mean power, in the band of primary frequency control. In single-bus models of the three North American interconnections, the campus size at which the frequency swing reaches the governor deadband is 4 to 7 times smaller than for the same waveform at \SIrange{0.5}{1}{\hertz}, and \SIrange{0.4}{0.7}{\giga\watt} for a Texas-sized system; a closed-form screening rule gives this size from the cadence, amplitude, system inertia and deadband. On the WECC 179-bus system with deadbanded governors and voltage-dependent loads, the frequency swing scales with the reach, the share of the campus swing that reaches the generators (0.35--0.94), and at least 97\,\% of the power swing between areas lies below \SI{0.6}{\hertz}. Inside the deadband, the lowest inter-area mode, next to the third harmonic of the cadence, falls from \SI{0.31}{\hertz} to \SI{0.25}{\hertz} and loses more than half of its damping.
\end{abstract}

\begin{IEEEkeywords}
AI data centers, forced oscillations, governor deadband, inter-area oscillations, load modeling, primary frequency control.
\end{IEEEkeywords}

\section{Introduction}\label{sec:intro}

\IEEEPARstart{L}{arge} language models are trained in synchronous steps. In each step, every graphics processing unit (GPU) processes its share of a batch, and all GPUs then exchange results before the next step begins. The power drawn by a training campus therefore rises and falls with every step. Campuses are now planned at hundreds of megawatts to more than a gigawatt, and this periodic demand concerns system operators. The North American Electric Reliability Corporation (NERC) has described the risks of such loads \cite{nerc2025largeloads}, utilities have begun to limit their peak-to-peak variation \cite{pnnl39191}, and phasor measurements at a \SI{100}{\mega\watt} data center show sustained oscillations at \SIrange{0.2}{0.7}{\hertz} \cite{mishra2026dominion}. How the grid reacts to such a load depends first on how fast the load fluctuates, because different parts of the system respond at different time scales.

A load that fluctuates at a few tenths of a hertz to a few hertz acts as a source of forced oscillations. When its frequency lies near an inter-area mode, resonance can drive large power swings on tie-lines far from the source \cite{sarmadi2016resonance}. The literature on forced oscillations treats the forcing as an anomaly to be detected, located and removed \cite{ghorbaniparvar2017survey,maslennikov2021isone}. A training campus differs in this respect, because its forcing is the normal operation of the load and does not stop once its source is known.

Slower fluctuations, with periods between a few seconds and about a minute, hardly excite electromechanical modes but move the frequency of the whole system. In this band the frequency follows the balance of inertia, load damping and governor response \cite{kundur1994,anderson1990sfr}. Governors respond only after the frequency has left their deadband, which Order No.~842 of the Federal Energy Regulatory Commission limits to \SI{\pm 36}{\milli\hertz} for new generators \cite{ferc842}. The frequency response of the Eastern Interconnection has been tracked for many years \cite{ingleson2010tracking}, and governor deadbands and blocked governors have been identified as reasons why it is weaker than the installed capacity suggests \cite{eto2010frequency,kou2016deadband}. Deadbands can also sustain oscillations of the governors themselves \cite{mantzaris2014deadband}. These studies concern the loss of a generator or the behavior of the governors. A load that cycles continuously in this band, and moves the frequency into and out of the deadband in every cycle, has received little attention.

Grid studies of AI training loads have so far concentrated on the faster of the two bands, and they use assumed waveforms. Ko and Zhu \cite{kozhu2026tpwrs} model each training job as a random periodic profile with a fundamental frequency of \SIrange{0.5}{1.5}{\hertz} and show that it excites wide-area oscillations on the 179-bus system of the Western Electricity Coordinating Council (WECC). Krajacic \emph{et al.} \cite{krajacic2026forced} use a \SI{1}{\hertz} square wave between 50\,\% and 100\,\% of rated load, identify critical load locations, and show the role of the third and fifth harmonics. Chaudhary \emph{et al.} derive a resonance band for a square wave \cite{chaudhary2026resonance} and propose a statistical load model \cite{chaudhary2026hsmdc}, and studies of hosting limits \cite{kozhu2026hosting} and of load specifications \cite{gupta2026specs} also use synthetic waveforms. In these studies, the load fluctuates at or near \SI{1}{\hertz}, in the band of electromechanical modes, and the governors have no deadband or the mechanical power is constant. Zhang and Schuerhuber \cite{zhang2026multiscale} model the power of training jobs on several time scales, and Shamseldein \cite{shamseldein2026resonance} shows that a data center could also modulate its load on purpose to force resonance.

Power measurements of training jobs point to the slower band. Xie \emph{et al.} \cite{xie2026procieee} report step periods of about \SIrange{10}{13}{\second} in single-node traces, and public power traces now range from single GPUs to a training job on 64 nodes \cite{llmpowertrace2026,elsayed2026characterization,vercellino2026nlr,newkirk2025cmu}. Single-node traces do not show how the steps of many nodes add up, and none of the measurement studies contains a grid model. Field records of whole facilities disagree on the frequency (\SIrange{0.2}{1}{\hertz}) \cite{mishra2026dominion,nerc2025largeloads,pnnl39191}, and the step period is reported to grow with the size of the job \cite{choukse2025power}. These records are compatible with faster workloads and with harmonics of a slower cadence and do not distinguish the two. The cadence of a whole campus is therefore not settled, but the public traces of multi-node language-model training place it near \SI{0.1}{\hertz}, a tenth of the frequency assumed in the grid studies and inside the band where the deadband decides whether governors act at all.

The consequences of this cadence for the grid have not been studied. Primary frequency response is held for contingencies, and a load that pushes the frequency past the deadband every ten seconds would exercise it continuously. No rule yet gives the campus size at which a measured training load begins to cycle the governors through their deadband, and the modes that a load at \SI{0.1}{\hertz} and its harmonics meet in a network whose governors are inside their deadband are not known.

\begin{figure*}[!t]
\centering
\includegraphics[width=0.9\textwidth]{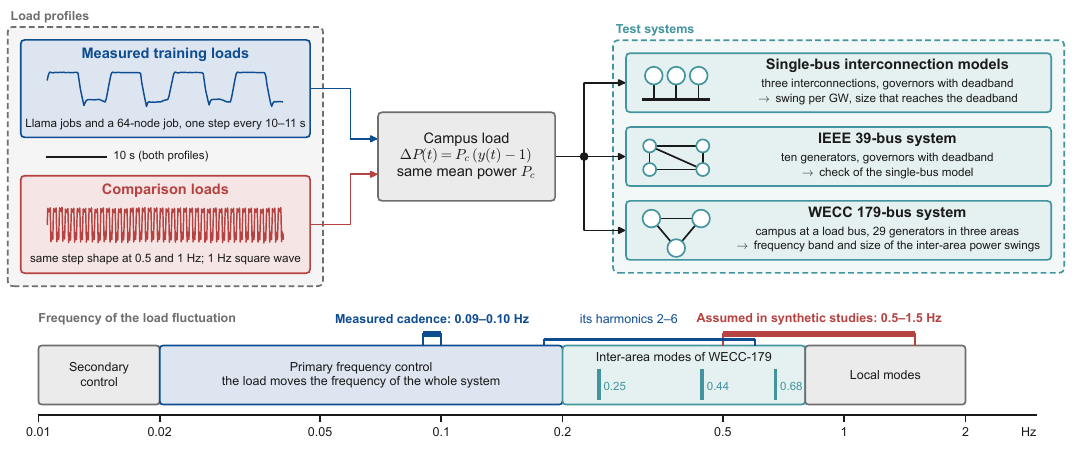}
\caption{Overview of the study. Measured loads and comparison loads are applied at the same campus mean power $P_c$ to three test systems. The frequency axis shows where each load acts.}
\label{fig:flow}
\end{figure*}

This paper addresses these gaps for the training of large language models, for which multi-node power measurements are public (\cref{fig:flow}). Its contributions are as follows.
\begin{itemize}
\item We derive a load model for grid studies from measured multi-node training jobs in two public datasets. It gives the step cadence, the harmonic amplitudes and the regularity of the load, and a coherence factor describes how the steps of the nodes add up within a job.
\item We propose a closed-form screening rule for the campus size at which the frequency swing reaches the governor deadband, check it on ensembles of single-bus models of the three North American interconnections, and quantify the governor response beyond this size.
\item We carry the single-bus result into the IEEE 39-bus and WECC 179-bus systems with deadbanded governors and voltage-dependent loads, and relate the two by the reach, the share of the campus swing that reaches the generators.
\item We identify the frequency band in which the measured load drives power swings between areas, and show that the governor deadband lowers the frequency and the damping of the lowest inter-area mode, which lies next to the third harmonic of the measured cadence.
\end{itemize}

\section{Measured Training Loads}\label{sec:data}

\subsection{Datasets and Waveforms}
The main dataset is the generative-AI power dataset of the National Laboratory of the Rockies (NLR) \cite{vercellino2026nlr}, which gives one power series per job, the sum of all GPU and processor readings on a \SI{0.2}{\second} grid. We use its 21 runs of Llama-2-70B fine-tuning on 2, 4, 8 and 16 nodes with four GPUs each. These jobs fine-tune low-rank adapters with a fixed batch per GPU, so the total batch grows with the number of nodes. The second dataset, from Carnegie Mellon University (CMU) \cite{newkirk2025cmu}, records the power of every node at about \SI{2}{\second} intervals, and from it we use a GPT-3 pre-training job on 64 nodes (512 GPUs). All quantities are computed on the steady part of each run. The diffusion-model runs of the NLR dataset, whose periodic phases occupy a smaller share of the run as the number of nodes grows, are outside the scope of this paper.

\begin{figure}[!t]
\centering
\includegraphics[width=0.9\columnwidth]{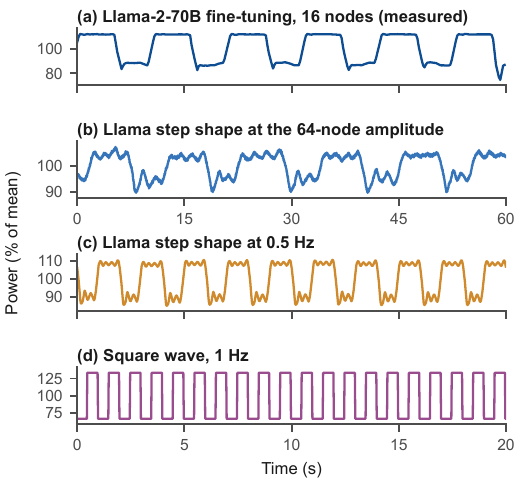}
\caption{Load profiles relative to mean power, over \SI{60}{\second} in (a) and (b) and \SI{20}{\second} in (c) and (d). (a) Measured Llama job. (b) Llama step shape with the cadence and amplitude of the 64-node job. (c) Llama step shape at \SI{0.5}{\hertz}. (d) \SI{1}{\hertz} square wave. In all figures, measured loads are blue and comparison loads are in warm colors.}
\label{fig:profiles}
\end{figure}

The measured power is a regular step waveform with a period of about \SIrange{10}{11}{\second} (\cref{fig:profiles}). The Llama jobs spend 55\,\% of each step at high power and the rest at low power, when the nodes exchange and offload parameters.

\subsection{Step Cadence and Harmonic Amplitudes}
We describe each profile by its \emph{step cadence} $\fz$ (the inverse of the step period) and by the amplitude of each harmonic relative to the mean power $\bar P$, which we define as
\begin{equation}
a_h = \frac{1}{\bar P}\sqrt{2\int_{(h-1/2)\fz}^{(h+1/2)\fz} S_P(f)\,\mathrm{d}f},
\label{eq:ah}
\end{equation}
where $S_P$ is the power spectral density of the job power, estimated with Welch's method \cite{welch1967} on \SI{600}{\second} Hann segments with 50\,\% overlap. For a perfectly periodic load, $a_h$ is the amplitude of the $h$th Fourier component. We integrate over a band because the step timing drifts slightly during a run, which spreads each spectral line over neighboring frequencies.

\begin{figure}[!t]
\centering
\includegraphics[width=0.9\columnwidth]{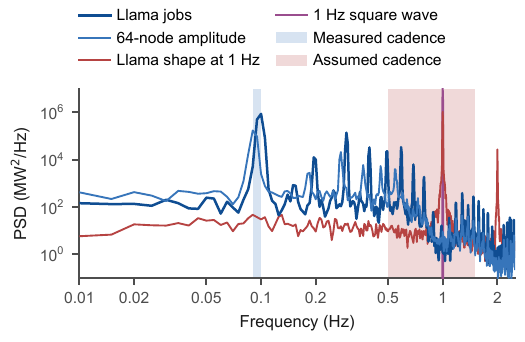}
\caption{Power spectral density of the load of a \SI{1}{\giga\watt} campus.}
\label{fig:psd}
\end{figure}

\Cref{tab:forcing} lists the load profiles used in this paper, and \cref{fig:psd} shows their spectra. The Llama jobs have a cadence between \SI{0.094}{\hertz} and \SI{0.099}{\hertz}, and their fundamental amplitude rises from 0.110 on 2 nodes to 0.150 on 16 nodes (95\,\% bootstrap intervals over runs within $\pm 0.01$). The 64-node GPT-3 job has a cadence of \SI{0.0915}{\hertz} and an amplitude of 0.055. In the Llama jobs the step period varies by about 1\,\% from step to step (median coefficient of variation per node count 0.4--1.0\,\%).

The synthetic models of the literature differ from these measurements in frequency, regularity and amplitude. About 92\,\% of the fluctuation of the Ko and Zhu model \cite{kozhu2026tpwrs} lies above \SI{0.4}{\hertz}, where the measured jobs contain little power, and the model assumes a step-to-step variation of 10\,\%, about ten times more than measured. The square wave of Krajacic \emph{et al.} \cite{krajacic2026forced} has $a_1 = 0.43$, about three times the measured amplitude. Because these models differ from the measurements in several properties at once, we isolate the effect of the cadence with the measured Llama step shape itself, moved to \SI{0.5}{\hertz} and to \SI{1}{\hertz} at unchanged amplitude. The \SI{1}{\hertz} square wave is kept as a third comparison load.

\begin{table}[!t]
\centering
\caption{Load Profiles Applied at Equal Campus Power}
\label{tab:forcing}
\footnotesize
\setlength{\tabcolsep}{3pt}
\begin{tabular}{@{}lccl@{}}
\toprule
Profile & $\fz$ (\si{\hertz}) & $a_1$ & Role \\
\midrule
\multicolumn{4}{@{}l}{\emph{Measured}} \\
Llama jobs, 2--16 nodes & 0.094--0.099 & 0.11--0.15 & upper case \\
64-node amplitude$^{a}$ & 0.0915 & 0.055 & central case \\
\midrule
\multicolumn{4}{@{}l}{\emph{Comparison}} \\
Llama shape at \SI{0.5}{\hertz}$^{b}$ & 0.5 & 0.11--0.15 & cadence only \\
Llama shape at \SI{1}{\hertz}$^{b}$ & 1.0 & 0.11--0.15 & cadence only \\
\SI{1}{\hertz} square wave \cite{krajacic2026forced} & 1.0 & 0.43 & synthetic \\
\bottomrule
\end{tabular}

\smallskip
\raggedright $^{a}$ Llama step shape with the cadence and amplitude measured on the 64-node CMU GPT-3 job (\cref{sec:aggregation}). $^{b}$ Step generator of the Llama jobs at the shifted cadence, with the same step shape and amplitude and without the broadband component.
\end{table}

\subsection{Sensor Bandwidth}
\begin{figure}[!t]
\centering
\includegraphics[width=0.9\columnwidth]{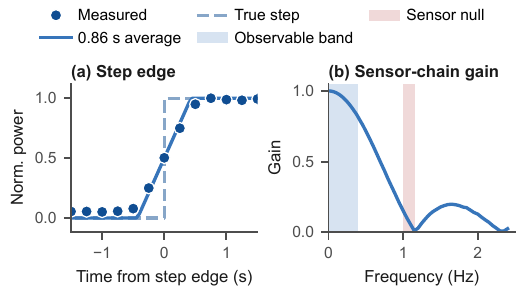}
\caption{Effect of the power sensors. (a) Median rising step edge of a 16-node Llama run and a step after a \SI{0.86}{\second} running average. (b) Ratio of recorded to true amplitude.}
\label{fig:sensor}
\end{figure}

GPU power sensors report a running average over about one second, so the measured jobs could contain fluctuations near \SI{1}{\hertz} that the sensors do not show. About 6,500 step edges of the Llama runs and the decay of the harmonics place the averaging window between \SI{0.77}{\second} and \SI{1.01}{\second} (\cref{fig:sensor}). Such an average passes the cadence and its second and third harmonics almost unchanged, so the readings are reliable up to about \SI{0.4}{\hertz}. The three components are under-read by 1--13\,\%, which we correct in every ensemble member.

Above \SI{0.4}{\hertz} the measurements give only an upper bound. The largest broadband fluctuation compatible with the Llama data, relative to mean power, is 0.03 in \SIrange{0.4}{0.8}{\hertz}, 0.02 in \SIrange{0.8}{1.2}{\hertz} and 0.03 in \SIrange{1.2}{2.0}{\hertz}. A broadband load with the spectral shape of the Ko and Zhu model can therefore have at most 55--61\,\% of the size that the model assumes. Only narrow lines at \SIrange{1.0}{1.2}{\hertz}, where the sensor is blind, cannot be excluded.

The cadence of the CMU job, \SI{0.0915}{\hertz}, is not an artifact of its \SI{2}{\second} sampling. One training step needs at least \SI{5.9}{\second} of computation on this hardware, so the cadence cannot exceed \SI{0.168}{\hertz}, and a Lomb--Scargle periodogram \cite{scargle1982} on the irregular time stamps of the 64 nodes peaks at \SI{0.0915}{\hertz}, with every alias candidate at most 4\,\% of this peak.

\subsection{Aggregation Across Nodes}\label{sec:aggregation}
A campus contains far more nodes than the measured jobs, so its load depends on how the steps of the nodes add up. Synchronous training ends every step with an exchange among all nodes, and the step boundaries are therefore shared. The per-node CMU data show how much of the fluctuation survives in the sum. In the 64-node job, a single node fluctuates with $a_1 = 0.094$ (0.078--0.108 across nodes) and the job total with $a_1 = 0.055$. We define the \emph{coherence factor} $\kappa$ as the fundamental amplitude of the sum divided by the sum of the amplitudes of the nodes, so that $\kappa = 1$ means addition in phase. The 64-node job has $\kappa = 0.58$ (0.57--0.60 over the four quarters of the run). Corrected for the \SI{2}{\second} sampling, it is 0.62--0.66. The rest of the loss is fluctuation that differs between nodes, and aligning the node series in time does not recover it.

\begin{figure}[!t]
\centering
\includegraphics[width=0.9\columnwidth]{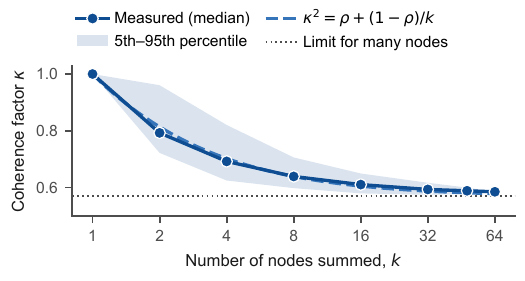}
\caption{Coherence factor of the summed power of $k$ random nodes of the 64-node CMU job (300 subsets per $k$), with the relation for $\rho = 0.32$.}
\label{fig:kappa}
\end{figure}

The coherence does not fall further as the job grows. For $N$ nodes of equal amplitude with a mean pairwise correlation $\rho$ of their fluctuation, the variance of the sum gives $\kappa^2 = \rho + (1-\rho)/N$. Random subsets of the 64 nodes follow this relation with $\rho = 0.32$ (\cref{fig:kappa}), for which $\kappa$ tends to 0.57 as $N$ grows. The 64-node job is already within 4\,\% of this limit, and the relative amplitude of the sum is 0.057 for 16 nodes and 0.055 for 32 to 64 nodes. The amplitude of the Llama jobs rises from 2 to 16 nodes (\cref{tab:forcing}); in these jobs the total batch grows with the number of nodes, so this trend also reflects the work per node.

The study therefore uses two amplitude cases. The central case takes the amplitude of the largest measured job, 0.055 on 64 nodes, and the upper case the Llama jobs of up to 16 nodes directly (0.11--0.15).

\section{System Frequency Under a Periodic Load}\label{sec:why}

\subsection{Frequency Swing Inside the Deadband}
A campus with mean power $P_c$ and normalized profile $y(t)$ (unit mean) is represented by the load deviation
\begin{equation}
\Delta P(t) = P_c\,\bigl(y(t)-1\bigr).
\label{eq:dp}
\end{equation}
The whole campus is thus assumed to follow one synchronous job, as in a dedicated training cluster, and $y(t)$ is a job-level profile of \cref{tab:forcing}.

\begin{figure}[!t]
\centering
\includegraphics[width=0.9\columnwidth]{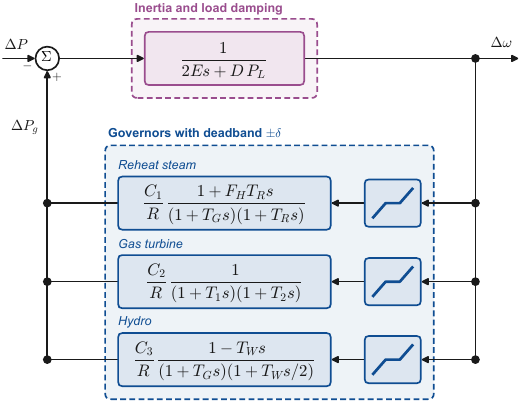}
\caption{Frequency model of an interconnection. Each governor class (responsive capacity $C_g$, droop $R$) responds only to the frequency deviation outside its deadband $\pm\delta$.}
\label{fig:sfr}
\end{figure}

The frequency of the center of inertia (COI) follows the system-frequency-response model of \cref{fig:sfr} \cite{anderson1990sfr,kundur1994},
\begin{equation}
2E\,\frac{\mathrm{d}\Delta\omega}{\mathrm{d}t} = \sum_g \Delta P_g - \Delta P - D P_L\,\Delta\omega,
\label{eq:swing}
\end{equation}
where $\Delta\omega$ is the per-unit frequency deviation, $E$ is the kinetic energy of the rotating machines, $P_L$ is the system load, $D$ is the load damping and $\Delta P_g$ is the response of governor class $g$. Each governor acts through a deadband of half-width $\delta$ without a step at its edge, as recommended in \cite{nerc2023pfc}. As long as $|\Delta f| < \delta$, the governors do not move, and only inertia and load damping oppose the load. For a load component of amplitude $a_h P_c$ at frequency $h\fz$, \cref{eq:swing} then gives
\begin{equation}
|\Delta f_h| = \frac{f_n\,a_h P_c}{\bigl|\,j\,4\pi h\fz E + D P_L\bigr|} \approx \frac{f_n\,a_h P_c}{4\pi h\fz E},
\label{eq:inertial}
\end{equation}
with $f_n = \SI{60}{\hertz}$. The swing is therefore inversely proportional to the frequency of the load component. The same megawatts move the system frequency ten times further at \SI{0.1}{\hertz} than at \SI{1}{\hertz}, because the machines have ten times longer to speed up and slow down in each cycle.

\begin{figure}[!t]
\centering
\includegraphics[width=0.9\columnwidth]{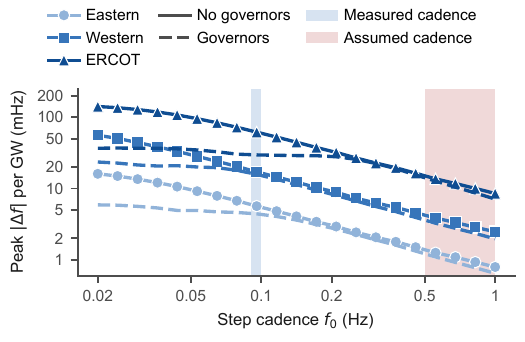}
\caption{Peak frequency deviation per gigawatt against the step cadence, for the Llama step shape scaled to $a_1 = 0.13$ (baseline parameters, $D = 1$, median of 256 realizations). The governors (20\,\% of capacity) are shown without deadband as a linear reference.}
\label{fig:f0sweep}
\end{figure}

\Cref{fig:f0sweep} shows this scaling with the full model of \cref{fig:sfr}, for the Llama step shape stretched to cadences between \SI{0.02}{\hertz} and \SI{1}{\hertz} at a fixed amplitude. Governors without deadband (dashed lines) reduce the swing most below about \SI{0.1}{\hertz} (by half at the measured cadence in the system of the Electric Reliability Council of Texas, ERCOT) and by 15--20\,\% at \SIrange{0.5}{1}{\hertz}, and real governors act only after the swing has crossed the deadband.

\subsection{Frequency Bands}
The inverse dependence on frequency in \cref{eq:inertial} separates the load spectrum into three bands. Below about \SI{0.02}{\hertz}, secondary control corrects the frequency. Between \SI{0.02}{\hertz} and about \SI{0.2}{\hertz}, the load moves the frequency of the whole system, and governors are the only defense. Above about \SI{0.2}{\hertz}, the system frequency moves less, but the load can excite electromechanical modes, of which the inter-area modes occupy the lower part of the band. The four major inter-area modes of the Western Interconnection lie near 0.25, 0.4, 0.6 and \SI{0.8}{\hertz} \cite{byrne2012modes}, and modes of single plants or areas lie mostly between 0.8 and \SI{2}{\hertz} \cite{kundur1994}. The measured cadence lies in the second band, and its second to sixth harmonics (\SIrange{0.2}{0.6}{\hertz}) fall on the inter-area modes. The synthetic models place the fundamental at \SIrange{0.5}{1.5}{\hertz}, on the upper inter-area modes and on local modes.

\subsection{Screening Rule}
The governors begin to respond when the peak of the swing reaches the deadband $\delta$. This peak exceeds the first-harmonic amplitude $|\Delta f_1|$ of \cref{eq:inertial} by a peak factor $k_p$, because the harmonics and the slow variation of the load add to it. The campus mean power at which the peak reaches the deadband is therefore
\begin{equation}
P_c^{*} = \frac{\delta}{k_p\,f_n\,a_1}\,\sqrt{(4\pi\fz E)^2 + (D P_L)^2}.
\label{eq:rule}
\end{equation}
We propose \cref{eq:rule} as a screening rule that needs only the cadence and the amplitude of the load, the kinetic energy, load and load damping of the system, and the deadband. \Cref{sec:freq} gives $k_p$ and the accuracy of the rule for the measured loads.

\section{Test Systems and Modeling Assumptions}\label{sec:setup}

The load profiles of \cref{tab:forcing} are applied through \cref{eq:dp} at the same campus mean power to three test systems: single-bus models of three interconnections (\cref{sec:freq}), the IEEE 39-bus system and the WECC 179-bus system (\cref{sec:network}). The realizations of the upper case come from a step generator fitted to each measured Llama run (step shape, period, duty cycle and their variation). On runs that were not used for fitting, it reproduces the harmonic amplitudes and the root-mean-square fluctuation with median errors of at most 6\,\%. The results are given for the two amplitude cases of \cref{sec:aggregation}, and inside the deadband they are proportional to the amplitude. If only a share $\varphi$ of the campus follows the job, or if the coherence factor differs by a factor $c$ from that of the profile used, the swing scales with $c\,\varphi$ and the campus sizes below with $1/(c\,\varphi)$.

Three modeling assumptions hold in all test systems. Every governor has 5\,\% droop behind the deadband of \cref{sec:why}, \SI{\pm 36}{\milli\hertz} in the Eastern and Western models and in the network cases and \SI{\pm 17}{\milli\hertz} in the ERCOT model (\SI{\pm 34}{\milli\hertz} for its steam units). The campus is a constant-power load at unity power factor, as a load fed through converters that regulate their power. In the network cases, the active power of all other loads is proportional to voltage (constant current) with a load damping of $D = 1$, and their reactive power is proportional to the square of the voltage (constant impedance). This representation is a modeling choice, and it is the one used for the aggregate loads in \cite{krajacic2026forced}. Loads are voltage sensitive in the first \SIrange{30}{60}{\second} after a change and are treated as constant power only over minutes, after tap changers have acted \cite{ieeetf1995load}, so a voltage-dependent model fits a load cycle of \SI{10}{\second}.

The frequency swing is the deviation of the COI frequency from its mean over the evaluated window, and its peak is the 99.9th percentile of the absolute value. The \emph{deadband threshold} is the campus mean power at which this peak reaches the governor deadband.

The interconnection results use one Monte Carlo ensemble of 256 members per interconnection. A member has one draw of the grid parameters (inertia log-uniform and load uniform over the ranges of \cref{tab:sfr}, load damping $D$ uniform between 0 and 2), which all load profiles share, so the profiles are compared on the same grids and ratios between them are formed member by member. Medians are reported with 5th--95th percentile ranges. In the network cases, each of the two measured profiles has eight realizations, the two shifted profiles four and the square wave two, and medians over the realizations are reported. All models are integrated with a time step of \SI{0.01}{\second} over \SI{720}{\second} (interconnections), \SI{300}{\second} (IEEE 39) and \SI{360}{\second} (WECC-179), and the first \SI{120}{\second} (\SI{60}{\second} for IEEE 39) are discarded.

\section{Frequency Swing in Single-Bus Interconnection Models}\label{sec:freq}

\subsection{Parameters and Deadbands}
The model of \cref{fig:sfr} is set up for the Eastern Interconnection, the Western Interconnection and ERCOT with the parameters of \cref{tab:sfr}. Governors are reheat steam units ($T_G = \SI{0.2}{\second}$, $T_R = \SI{8}{\second}$, $F_H = 0.3$), gas units ($T_1 = \SI{0.4}{\second}$, $T_2 = \SI{0.1}{\second}$) and hydro units ($T_G = \SI{5}{\second}$, $T_W = \SI{1.5}{\second}$), in a steam/gas/hydro mix of 0.5/0.4/0.1 in the Eastern, 0.3/0.4/0.3 in the Western and 0.2/0.8/0 in the ERCOT model. The online capacity is taken as $P_L/0.8$, and the responsive share $r$ is the part of it whose governors respond; it is 20\,\% unless stated otherwise.

The deadbands of \cref{tab:sfr} are the largest that the rules allow. In ERCOT, the regional standard limits all generating units except steam and hydro units with mechanical governors to \SI{\pm 17}{\milli\hertz} \cite{baltre2}. In the Eastern and Western Interconnections, \SI{\pm 36}{\milli\hertz} is the largest deadband allowed for new generators and recommended for the others \cite{ferc842,nerc2023pfc}. The threshold is proportional to the deadband, so \cref{tab:freq} also gives the Eastern and Western values for \SI{\pm 17}{\milli\hertz}. With its deadband, the ERCOT model reproduces the frequency response that NERC measures \cite{nerc2025fraa,nerc2012procedure} when 71--88\,\% of the online capacity responds, and the Eastern model does so with a share of 15--21\,\%. The response beyond the threshold is therefore given for shares of 20\,\% and 100\,\%.

Reaching the deadband is not a violation, and ordinary frequency variations do so as well. The threshold marks the campus size beyond which the governors would respond to the campus in every training step, so that primary response, which is held for contingencies, would be exercised continuously.

\begin{table}[!t]
\centering
\caption{Parameters of the Interconnection Models (Baseline and Range)}
\label{tab:sfr}
\footnotesize
\setlength{\tabcolsep}{3.5pt}
\begin{tabular}{@{}lccc@{}}
\toprule
 & $E$ (\si{\giga\watt\second}) & $P_L$ (\si{\giga\watt}) & Deadband (\si{\milli\hertz}) \\
\midrule
Eastern & 1500 [1019, 1694] & 400 [250, 550] & $\pm 36$ \\
Western & 520 [440, 840] & 100 [70, 150] & $\pm 36$ \\
ERCOT & 130 [100, 400] & 50 [35, 75] & $\pm 17$ \\
\bottomrule
\end{tabular}

\smallskip
\raggedright Sources: inertia \cite{eipc2020,wecc2025inertia,ercot2024inertia}; deadbands \cite{ferc842,nerc2023pfc,baltre2}.
\end{table}

\subsection{Deadband Threshold}

A campus of a few hundred megawatts would reach the governor deadband of an ERCOT-sized system, and one of several gigawatts that of the Eastern or Western Interconnection (\cref{tab:freq}). In an ERCOT-sized system, a campus with the Llama step shape would reach the \SI{\pm 17}{\milli\hertz} deadband at \SI{0.69}{\giga\watt} in the central case and at \SI{0.37}{\giga\watt} in the upper case (5th--95th percentiles \SIrange{0.37}{1.31}{\giga\watt} and \SIrange{0.19}{0.70}{\giga\watt}). The thresholds are 4.1 and \SI{2.3}{\giga\watt} in the Western Interconnection and 10.6 and \SI{5.4}{\giga\watt} in the Eastern Interconnection. The grid, not the load, accounts for most of the spread. In ERCOT, the grid parameters alone reproduce 80\,\% of the variance of the threshold and the load realizations alone 10--13\,\%.

\begin{table}[!t]
\centering
\caption{Frequency Swing Inside the Deadband and Deadband Threshold (Medians of 256 Members; E: Eastern, W: Western, T: ERCOT)}
\label{tab:freq}
\footnotesize
\setlength{\tabcolsep}{2.6pt}
\begin{tabular}{@{}lccccccc@{}}
\toprule
 & \multicolumn{3}{c}{Swing (\si{\milli\hertz\per\giga\watt})} & \multicolumn{3}{c}{Threshold$^{a}$ (\si{\giga\watt})} & \\
\cmidrule(lr){2-4}\cmidrule(lr){5-7}
Profile & E & W & T & E & W & T & $k_p{}^{b}$ \\
\midrule
Llama jobs & 6.6 & 15.6 & 46.2 & 5.4 & 2.3 & 0.37 & 1.4 \\
64-node amplitude & 3.4 & 8.7 & 24.8 & 10.6 & 4.1 & 0.69 & 1.7 \\
\midrule
Llama shape at \SI{0.5}{\hertz} & 1.6 & 4.0 & 11.9 & 22 & 9.0 & 1.4 & 1.8 \\
Llama shape at \SI{1}{\hertz} & 0.95 & 2.3 & 6.8 & 38 & 15.6 & 2.5 & 2.0 \\
\SI{1}{\hertz} square wave & 1.9 & 4.1 & 12.4 & 19 & 8.7 & 1.4 & 1.2 \\
\bottomrule
\end{tabular}

\smallskip
\raggedright $^{a}$ Deadband \SI{\pm 36}{\milli\hertz} (E, W) and \SI{\pm 17}{\milli\hertz} (T). With \SI{\pm 17}{\milli\hertz}, the Eastern and Western thresholds of the measured loads are 2.6 and \SI{1.1}{\giga\watt} (Llama jobs) and 5.0 and \SI{1.9}{\giga\watt} (64-node amplitude). $^{b}$ Median peak factor of \cref{eq:rule}.
\end{table}

\Cref{eq:rule} reproduces these results. Its first-harmonic amplitude gives the root-mean-square swing of the ensemble within 1\,\% for the Llama jobs and within 6\,\% for the 64-node amplitude. The peak factor $k_p$ has a median of 1.4 for the Llama jobs and 1.7 for the 64-node amplitude (\cref{tab:freq}), and it is the same in the three interconnections within 0.1 and 0.2. \Cref{eq:rule} with these values gives the threshold of 90\,\% of the members within $-20$\,\% and $+51$\,\% (Llama jobs) and within $-19$\,\% and $+72$\,\% (64-node amplitude). The largest deviations occur in members with low load damping, and a conservative estimate uses the 95th percentile of $k_p$, 2.1 for the Llama jobs and 2.9 for the 64-node amplitude.

\subsection{Effect of the Step Cadence}
\begin{figure}[!t]
\centering
\includegraphics[width=0.9\columnwidth]{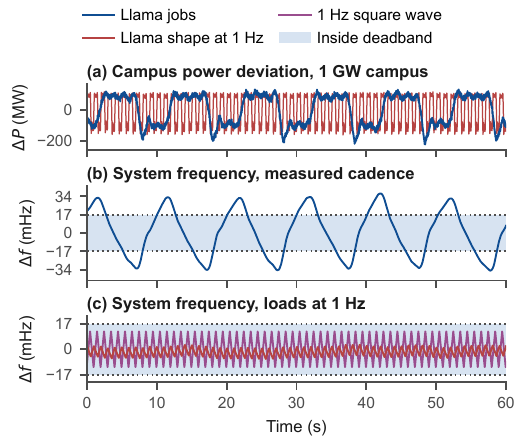}
\caption{A \SI{1}{\giga\watt} campus in an ERCOT-sized system with deadbanded governors, for the ensemble member with the median Llama peak ($E = \SI{208}{\giga\watt\second}$).}
\label{fig:ercot}
\end{figure}

The cadence alone changes the threshold several times over. \Cref{fig:ercot} shows its effect in the time domain for a \SI{1}{\giga\watt} campus in an ERCOT-sized system. The Llama profile drives the frequency through the deadband in every step, and the same profile at \SI{1}{\hertz} moves the frequency about one fifth as far. On the same grids, the threshold of the Llama step shape is 4.0--4.1 times higher at \SI{0.5}{\hertz} than at the measured cadence and 6.9--7.1 times higher at \SI{1}{\hertz}. A single-bus study that places a training load at \SIrange{0.5}{1}{\hertz} therefore overstates the campus size that a system can host without governor action by these factors. They are below the ratios of the cadences, 5.3 and 10.5, because $k_p$ is 1.8 at \SI{0.5}{\hertz} and 2.0 at \SI{1}{\hertz}. The \SI{1}{\hertz} square wave has a threshold 3.5--3.7 times higher than the Llama jobs, although its amplitude is three times larger.

\subsection{Governor Response Beyond the Threshold}
\begin{figure}[!t]
\centering
\includegraphics[width=0.9\columnwidth]{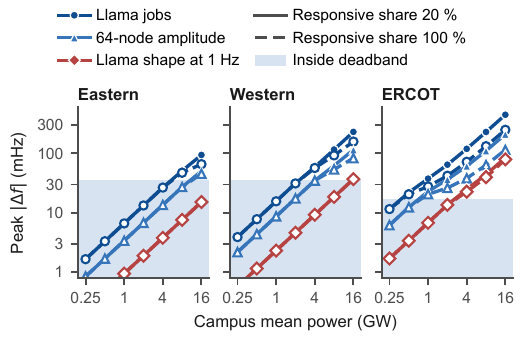}
\caption{Median peak frequency deviation against campus mean power with deadbanded governors, for responsive shares of 20\,\% and 100\,\% of the online capacity.}
\label{fig:bracket}
\end{figure}

Beyond the threshold, more responsive capacity lowers the peak of the swing but hardly changes the time that the frequency spends outside the deadband (\cref{fig:bracket}). In ERCOT, a \SI{1}{\giga\watt} campus in the upper case would keep the frequency outside the deadband for 61--63\,\% of the time with a responsive share of either 20\,\% or 100\,\%. The governors reduce its peak by 16\,\% with a share of 20\,\% and by 40\,\% with 100\,\%, and the mean absolute governor power, taken from the power balance of \cref{eq:swing}, is 24 and \SI{51}{\mega\watt}. In the central case, the same campus is outside the deadband for 8--9\,\% of the time, and a \SI{2}{\giga\watt} campus for 55--56\,\%, with a mean governor power of \SIrange{9}{19}{\mega\watt} per gigawatt of campus. Once every step crosses the deadband, the governors follow the swing about 8,000 times per day, and the more capacity responds, the more primary response moves with every training step. With the Llama shape at \SI{1}{\hertz}, the frequency stays inside the deadband up to \SI{2}{\giga\watt}.

\subsection{Multiple Jobs and On-Site Storage}\label{sec:storage}
The thresholds above assume one synchronous job on the campus, and splitting the campus into independent jobs raises them. With $M$ jobs of equal size, the root-mean-square swing falls as $1/\sqrt{M}$, and the threshold follows the peak. In the central case it rises about as $\sqrt{M}$, 2.1--2.2 times with four jobs and 4.0--4.2 times with 16. In the upper case, whose jobs differ in cadence, the peaks of the jobs coincide from time to time and the threshold rises more slowly, 1.6 times with four jobs and 3.1--3.2 times with 16. A campus split into 16 independent jobs would reach the ERCOT deadband at \SI{1.2}{\giga\watt} in the upper case and at \SI{2.9}{\giga\watt} in the central case. A single-bus model does not distinguish locations, so the same factors hold for the total power of $M$ independent campuses of equal size in one interconnection.

Storage at the campus is the other way to raise the threshold. As a first estimate, an ideal store supplies the difference between the campus power and its low-pass-filtered value (first-order filter with a cutoff of \SI{0.02}{\hertz}, one fifth of the cadence), and the thresholds are recomputed for the filtered power (\cref{tab:storage}). The power rating equals the height of the power step and hardly changes with the cutoff, whereas the energy that moves in and out of the store in one cycle is below \SI{0.2}{\mega\watt\hour} per gigawatt of campus. The store is therefore sized by power. It would be cycled about 8,000 times per day, and a store with this power rating and one hour of storage (a rating of 1C) would pass 5.5--5.8 equivalent full cycles per day. This duty calls for power-dense storage with a long cycle life.

\begin{table}[!t]
\centering
\caption{Storage That Smooths the Campus Power (Cutoff \SI{0.02}{\hertz}), per Gigawatt of Campus}
\label{tab:storage}
\footnotesize
\setlength{\tabcolsep}{3pt}
\begin{tabular}{@{}lcc@{}}
\toprule
 & Llama jobs & 64-node amplitude \\
\midrule
Power rating (\si{\mega\watt}) & 212 & 86 \\
Energy swing per cycle (\si{\mega\watt\hour}) & 0.16 & 0.08 \\
Cycles per day & 8,300 & 7,900 \\
Equivalent full cycles per day at 1C & 5.8 & 5.5 \\
Threshold, times the value without storage & 3.3--3.7 & 2.4--2.8 \\
ERCOT threshold (\si{\giga\watt}) & 1.31 & 1.84 \\
\bottomrule
\end{tabular}
\end{table}

\section{Multi-Machine Network Studies}\label{sec:network}

A single-bus model assumes that the whole swing of the campus power reaches the generators and that all machines move together. Two network cases test both under the modeling assumptions of \cref{sec:setup}. Both are simulated in ANDES \cite{cui2021andes} with all exciters and power system stabilizers in service. The campus is added as a time-varying load at one bus, and all other loads are scaled down by a common factor that removes the same total power, so that the system load and the dispatch do not change.

We call the share of the campus swing that appears in the total electrical power of the generators the \emph{reach}. The reach is below one when the other loads respond to voltage, because the voltage at the load buses falls as the campus draws more power and these loads then draw less. We compute it as the least-squares gain of the generator power on the campus power,
\begin{equation}
\gamma = \frac{\sum_t \Delta P(t)\,\Delta P_G(t)}{\sum_t \Delta P(t)^2},
\label{eq:reach}
\end{equation}
where $\Delta P$ is the load deviation of \cref{eq:dp} and $\Delta P_G$ is the deviation of the total generator power, both taken from their means over the evaluated window. The generators thus supply about $\gamma\,\Delta P$, so to a first approximation the frequency swing in a network is $\gamma$ times the single-bus value and the deadband threshold is $P_c^{*}/\gamma$ with $P_c^{*}$ from \cref{eq:rule}.

\subsection{IEEE 39-Bus System}
The IEEE 39-bus system \cite{athay1979} (ten machines, \SI{6}{\giga\watt} of load) is compared with its own single-bus equivalent, which has the same inertia, load, load damping and governors. The campus is placed at bus 16 with 0.5, 1 and 2 times the threshold of the equivalent, for deadbands of \SI{\pm 17}{\milli\hertz} and \SI{\pm 36}{\milli\hertz}, which gives campus sizes of \SIrange{0.05}{1.2}{\giga\watt} for the measured loads.

The single-bus model is accurate for the power that reaches the generators (\cref{tab:ieee39}). With constant-power loads, the peak swing of the network agrees with that of the equivalent within 5\,\%. With voltage-dependent loads the network swing is 0.76--0.83 of the single-bus value, and the reach is 0.69. When the input of the equivalent is the measured generator power, it reproduces the network within 1\,\% in the median for both load models. With the campus power as its input, the single-bus model therefore gives an upper bound on the swing and a lower bound on the threshold.

This check covers the measured cadence. With the comparison loads at \SI{1}{\hertz} and campus sizes of \SIrange{0.4}{1.2}{\giga\watt}, the swing of the COI is 0.53--0.65 of the single-bus value, because each governor responds to the speed of its own machine and single machines leave the deadband while the COI stays inside it.

\begin{table}[!t]
\centering
\caption{IEEE 39-Bus System: Peak Frequency Swing Relative to the Single-Bus Equivalent, Median (Range Over All Runs)}
\label{tab:ieee39}
\footnotesize
\setlength{\tabcolsep}{2.5pt}
\begin{tabular}{@{}llccc@{}}
\toprule
 & & \multicolumn{2}{c}{Input of the equivalent} & \\
\cmidrule(lr){3-4}
Loads & Profile & Campus power & Generator power & Reach \\
\midrule
Voltage & Llama jobs & 0.76 (0.70--0.84) & 1.00 (0.97--1.02) & 0.69 \\
dependent & 64-node amplitude & 0.83 (0.77--1.03) & 1.01 (0.98--1.08) & 0.69 \\
\midrule
Constant & Llama jobs & 1.02 (0.99--1.04) & 1.01 (0.98--1.02) & 1.02 \\
power & 64-node amplitude & 1.02 (1.01--1.05) & 1.01 (0.97--1.07) & 1.02 \\
\bottomrule
\end{tabular}
\end{table}

\subsection{WECC 179-Bus System}
We use the WECC 179-bus case of ANDES, the tool and case used by Ko and Zhu \cite{kozhu2026tpwrs}. It has \SI{60.8}{\giga\watt} of load, three areas connected by six tie-lines, and 29 generators with a kinetic energy of \SI{419}{\giga\watt\second}. Area 1 holds 15 of the 29 generators and 64\,\% of this energy. The governors of the case as distributed, all steam-turbine models, have no deadband. We add a deadband of \SI{\pm 36}{\milli\hertz} to each of them; with a deadband of zero, the modified model reproduces the original case. The campus is placed in turn at the four largest load buses of each area. The interchange is the power exchanged between two areas.

\subsubsection{Modes Inside the Deadband} Inside the deadband, the inter-area modes are those of the system without governor response, and the lowest of them is slower and less damped (\cref{tab:modes}). With governors that have no deadband, the lowest mode of the case without campus lies at \SIrange{0.31}{0.33}{\hertz} and is well damped. Inside the deadband it lies \SI{0.06}{\hertz} lower with either load model, and its damping falls from 24.6\,\% to 9.8\,\% with voltage-dependent loads and from 12.9\,\% to 0.2\,\% with constant-power loads. The system with constant-power loads is small-signal unstable for a campus of \SIrange{0.25}{0.5}{\giga\watt} at any of the eight host buses in areas 2 and 3, whereas with voltage-dependent loads it is stable at 70 of the 72 combinations of host bus and campus size up to \SI{2}{\giga\watt}. This instability belongs to the reduced test case with that load model and is not a statement about the Western Interconnection. The network results below therefore use voltage-dependent loads, and constant-power loads are a sensitivity at two of the four host buses of area 1 (buses 30 and 79), where that case is stable.

\begin{table}[!t]
\centering
\caption{Lowest Inter-Area Modes of WECC-179 Without Campus: Frequency in \si{\hertz} (Damping Ratio)}
\label{tab:modes}
\footnotesize
\setlength{\tabcolsep}{2.2pt}
\begin{tabular}{@{}llccc@{}}
\toprule
Governors & Loads & Mode 1 & Mode 2 & Mode 3 \\
\midrule
No deadband & const. power & 0.33 (12.9\,\%) & 0.52 (5.6\,\%) & 0.69 (2.2\,\%) \\
In deadband & const. power & 0.27 (0.2\,\%) & 0.45 (1.5\,\%) & 0.65 (3.0\,\%) \\
\midrule
No deadband & voltage dep. & 0.31 (24.6\,\%) & 0.52 (8.3\,\%) & 0.80 (1.9\,\%) \\
In deadband & voltage dep. & 0.25 (9.8\,\%) & 0.44 (6.3\,\%) & 0.68 (4.7\,\%) \\
\bottomrule
\end{tabular}
\end{table}

\subsubsection{System Frequency} The frequency swing follows the reach. \Cref{tab:wecc} gives the results for a \SI{0.5}{\giga\watt} campus, which keeps the frequency inside the deadband at every host bus and, with the measured loads, moves the bus voltages by at most 1.9\,\% peak to peak. The reach is 0.78--0.94 for a campus in area 1 and 0.35--0.50 in areas 2 and 3, and the swing of the Llama jobs is 8.4--10.5 and \SIrange{4.3}{5.4}{\milli\hertz}, against \SI{10.9}{\milli\hertz} for the single-bus equivalent of the case. With constant-power loads the reach is 1.00 and the swing rises by 13 and 16\,\% at the two tested buses. At host buses 30, 79, 112 and 140, removing the load damping ($D = 0$) raises the frequency swing by 6--8\,\% and leaves the interchange swing within 1\,\%, and a campus power factor of 0.95 lagging lowers the two by 4--13\,\% and 4--11\,\%. A network with voltage-dependent loads thus hosts up to 2.5 times more than the single-bus threshold before the deadband is reached. In a size sweep at the four host buses of area 1 with a deadband of \SI{\pm 17}{\milli\hertz}, the Llama jobs reach the deadband at \SIrange{0.9}{1.1}{\giga\watt}, against \SI{0.8}{\giga\watt} for the equivalent, and a \SI{2}{\giga\watt} campus keeps the frequency outside the deadband for 50--61\,\% of the time. The 64-node amplitude, which is 0.4 of the Llama amplitude, reaches the deadband only at about \SI{2}{\giga\watt}.

\begin{figure}[!t]
\centering
\includegraphics[width=0.9\columnwidth]{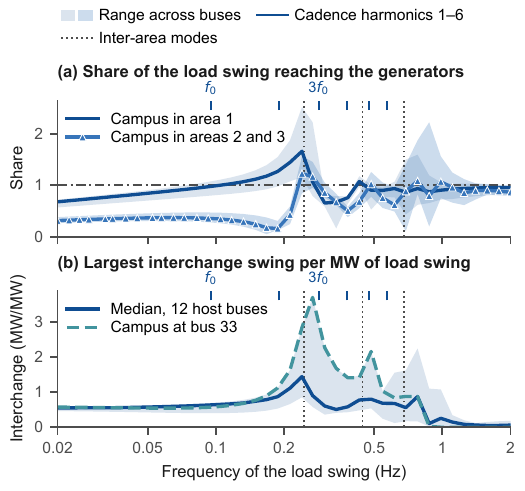}
\caption{WECC-179: response to a campus load against its frequency, from runs with a \SI{20}{\mega\watt} multisine load at the 12 host buses. (a) Reach, median over the host buses of the areas. (b) Largest interchange per megawatt of campus swing. The harmonics of the measured cadence and the three inter-area modes of \cref{tab:modes} are marked.}
\label{fig:frf}
\end{figure}

In the network, too, the measured cadence gives the largest frequency swing at equal amplitude, at all 12 host buses (\cref{tab:wecc}). The Llama jobs move the frequency 3.4--4.8 times more than the same shape at \SI{0.5}{\hertz} for a campus in area 1, 1.9 times more in area 2 and 2.5--2.8 times more in area 3, and 3.5--8.6 times more than the same shape at \SI{1}{\hertz}. The factors in areas 2 and 3 are below the single-bus value of 4 because the reach depends on the frequency of the load (\cref{fig:frf}(a)). For a campus in areas 2 and 3 it is 0.3--0.5 below \SI{0.15}{\hertz}, 0.8--1.3 near \SI{0.5}{\hertz} and 0.8--1.0 above \SI{1.5}{\hertz}, whereas for a campus in area 1 it rises from 0.6--0.7 at \SI{0.02}{\hertz} to about 1 at the cadence. The square wave, with three times the amplitude of the Llama jobs, moves the frequency by \SIrange{2.1}{4.0}{\milli\hertz}.

\begin{table}[!t]
\centering
\caption{WECC-179 With a \SI{0.5}{\giga\watt} Campus: Ranges Over the Four Host Buses of Each Area (Medians Over Realizations)}
\label{tab:wecc}
\footnotesize
\setlength{\tabcolsep}{3pt}
\begin{tabular}{@{}lccc@{}}
\toprule
 & Area 1 & Area 2 & Area 3 \\
\midrule
\multicolumn{4}{@{}l}{\emph{Reach}} \\
Llama jobs & 0.78--0.94 & 0.35--0.41 & 0.43--0.50 \\
\midrule
\multicolumn{4}{@{}l}{\emph{Peak frequency swing (\si{\milli\hertz})}} \\
Llama jobs & 8.4--10.5 & 4.3--4.8 & 4.6--5.4 \\
64-node amplitude & 4.5--5.5 & 2.3--2.6 & 2.6--3.1 \\
Llama shape at \SI{0.5}{\hertz} & 2.2--2.9 & 2.3--2.5 & 1.9--2.0 \\
Llama shape at \SI{1}{\hertz} & 1.0--1.3 & 0.8--1.2 & 1.1--1.3 \\
\SI{1}{\hertz} square wave & 2.1--3.0 & 2.1--3.8 & 2.9--4.0 \\
\midrule
\multicolumn{4}{@{}l}{\emph{Interchange swing, largest of the three area pairs (\si{\mega\watt} r.m.s.)}} \\
Llama jobs & 20--52 & 32--34 & 30--33 \\
64-node amplitude & 9--25 & 14--15 & 13--14 \\
Llama shape at \SI{0.5}{\hertz} & 22--102 & 27--33 & 40--45 \\
Llama shape at \SI{1}{\hertz} & 0.9--4.0 & 8--18 & 13--38 \\
\SI{1}{\hertz} square wave & 0.2--14 & 26--63 & 45--136 \\
\midrule
\multicolumn{4}{@{}l}{\emph{Share of the interchange variance (\SIrange{0.02}{2}{\hertz}) below \SI{0.6}{\hertz}}} \\
Llama jobs & 0.97--1.00 & 0.99--1.00 & 0.98--1.00 \\
64-node amplitude & 0.99--1.00 & 1.00 & 0.99 \\
\bottomrule
\end{tabular}
\end{table}

\subsubsection{Inter-Area Response} The measured load drives the interchange almost entirely below \SI{0.6}{\hertz}. For both measured profiles, at least 97\,\% of the variance of the interchange lies below this frequency at every host bus (\cref{tab:wecc}), and the frequency response of \cref{fig:frf}(b) explains why. At the cadence, 0.40--0.69 of the campus swing is carried between the areas, because the generators of all areas supply a load swing that is slow compared with the modes. This is a forced response and not a resonance, and at 11 of the 12 host buses the spectrum of the interchange peaks at the cadence itself. The response then rises to a peak at \SIrange{0.24}{0.27}{\hertz}, the lowest inter-area mode, where the interchange is 0.9--3.7 times the campus swing, and it has further peaks near the second and third modes. Above \SI{0.9}{\hertz} it falls below 0.1 for a campus in area 1.

\begin{figure}[!t]
\centering
\includegraphics[width=0.9\columnwidth]{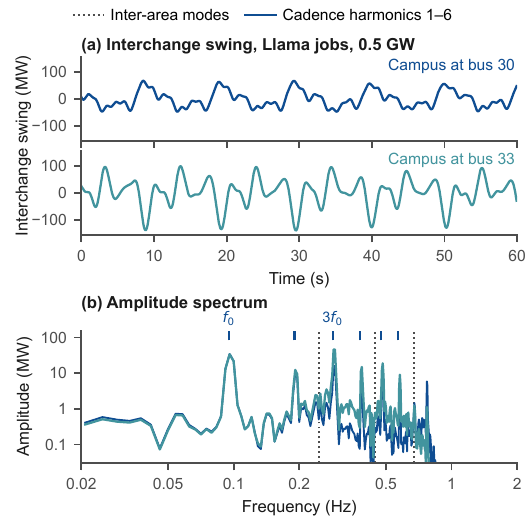}
\caption{WECC-179: interchange with a \SI{0.5}{\giga\watt} campus that follows a Llama job, at two host buses of area 1 (interchange between areas 1 and 3 for bus 30 and between areas 2 and 3 for bus 33). (a) Time series. (b) Amplitude spectrum.}
\label{fig:wecc}
\end{figure}

The harmonics of the measured cadence fall on the first of these peaks. The third harmonic of the Llama jobs lies at \SIrange{0.28}{0.30}{\hertz}. For a campus at bus 33, 77\,\% of the interchange swing lies between 0.2 and \SI{0.6}{\hertz} with a peak at \SI{0.29}{\hertz}, and the swing of \SI{52}{\mega\watt} r.m.s. is as large as the fluctuation of the campus itself (\SI{50}{\mega\watt} r.m.s.), although the third harmonic of the campus power is only about a third as large as the fundamental (measured $a_3 = 0.035$--0.046; \cref{fig:wecc}). With constant-power loads, where this mode is almost undamped, the interchange swing at the two tested host buses rises 2.0 and 1.5 times and its peak moves from the cadence to \SI{0.29}{\hertz}.

The size of the interchange swing, however, does not rank the measured load against the comparison loads (\cref{tab:wecc}). The Llama shape at \SI{0.5}{\hertz} lies next to the second mode and gives 0.8--2.0 times the swing of the measured load. The same shape at \SI{1}{\hertz} gives 1.6--27 times less at ten host buses and about 1.2 times more at two host buses of area 3, and the square wave ranges from almost no interchange swing in area 1 to 4.5 times that of the Llama jobs in area 3. The loads differ in the mode they test. A study with a load at \SIrange{0.5}{1.5}{\hertz} tests the second and higher modes. It does not test the lowest mode, which lies next to the third harmonic of the measured cadence and is less damped once the governors are inside their deadband.

\section{Discussion}\label{sec:discussion}

The campus sizes of this paper rest on the amplitude and the cadence of the measured jobs. The largest job with per-node measurements has 64 nodes, and a gigawatt campus has about a hundred thousand. The central case takes the relative amplitude of the 64-node job for that scale, which \cref{sec:aggregation} supports within one job. The step structure comes from synchronous training as such, whereas the cadence of \SIrange{0.09}{0.10}{\hertz} is the one observed in the public multi-node traces of language-model training and depends on the model, the batch size and the hardware. Another workload can be placed by its cadence and amplitude with \cref{eq:rule} and \cref{fig:f0sweep}, and with \cref{fig:frf} for the network response.

The profiles are measured at the GPUs but applied at the point of interconnection. Power-supply capacitors hold energy for tens of milliseconds and cannot smooth a \SI{10}{\second} cycle, and cooling adds a nearly constant demand. Field records support a largely unfiltered path, with swings of \SIrange{10}{15}{\mega\watt} on the transmission side of a \SI{100}{\mega\watt} data center \cite{mishra2026dominion}. Smoothing in the GPUs or in the power-delivery chain \cite{choukse2025power,gu2026buffer}, or with grid-forming storage at the campus \cite{ross2026gfm}, would face the power requirement of \cref{tab:storage}.

On the grid side, real loads lie between the two load models used here. The single-bus thresholds are the constant-power limit and should be used for screening, and a network study of a specific site needs a load model that is justified for that system. WECC-179 is a reduced equivalent without secondary control, so its magnitudes are specific to this case.

\section{Conclusion}\label{sec:conclusion}

Measured multi-node training jobs of large language models draw a regular step waveform at \SIrange{0.09}{0.10}{\hertz}, a tenth of the cadence assumed in recent grid studies. The fundamental of the load therefore lies in the band of primary frequency control and its harmonics on the lower inter-area modes. This cadence decides how large a campus can be before the governors act. In single-bus models, which give the limit for loads that do not respond to voltage, the frequency swing reaches the governor deadband at a campus size 4 to 7 times smaller than for the same load at \SIrange{0.5}{1}{\hertz}. The size is \SIrange{0.4}{0.7}{\giga\watt} for an ERCOT-sized system and several gigawatts for the Eastern and Western Interconnections, and the screening rule of \cref{eq:rule} gives it for other systems and workloads. On WECC-179 with voltage-dependent loads, the factor against the same load at \SI{0.5}{\hertz} is 1.9 to 4.8 across host buses. A larger campus would make the governors respond in every training step, so that primary response held for contingencies is cycled continuously, and more responsive capacity would lower the peak of the swing but leave the time spent outside the deadband almost unchanged. Two measures at the campus raise the threshold. Splitting the campus into 16 independent jobs raises it 3.1 to 4.2 times, and storage rated at \SIrange{86}{212}{\mega\watt} per gigawatt of campus raises it 2.4 to 3.7 times.

A network study of such a load has to represent the governor deadband and the voltage dependence of the loads. Inside the deadband, the lowest inter-area mode of WECC-179, which lies close to the third harmonic of the measured cadence, falls from \SI{0.31}{\hertz} to \SI{0.25}{\hertz} and its damping from 24.6\,\% to 9.8\,\%. The voltage dependence of the loads decides the reach (0.35--0.94 across host buses) and how well this mode is damped.

Future work should measure larger jobs and several jobs on one campus at node and facility level, and repeat the network study on full interconnection models with actual deadband settings, secondary control and measured load characteristics.

\balance
\bibliographystyle{IEEEtran}
\bibliography{refs}

\end{document}